\documentclass[runningheads]{llncs}
\usepackage{bm}
\usepackage{graphicx}
\usepackage[whole]{bxcjkjatype}
\usepackage[fleqn]{amsmath}
\usepackage{multirow}
\usepackage{ascmac}
\usepackage{color}
\usepackage{xcolor}
\usepackage{url}
\usepackage{xurl}
\usepackage{booktabs}
\usepackage[hidelinks]{hyperref}
\usepackage{array}
\usepackage{tabularx}
\usepackage{makecell}
\usepackage{bbding}

\begin{document}
\title{Impact of Response Length on Nugget-Level Stance Distribution in Conversational Search\thanks{This preprint has not undergone peer review or any post-submission improvements or corrections. The Version of Record of this submission is published in \textit{BESC 2026} and is available online at \url{https://doi.org/10.1007/978-981-92-6910-5_11}.}}
\titlerunning{Response Length and Nugget-Level Stance Distribution}

\author{Momo Kumano\inst{1}\orcidID{0009-0008-8826-4241} \and
Ken Tobioka\inst{1}\orcidID{0009-0001-7558-8297} \and
Takehiro Yamamoto\inst{1}\Envelope\orcidID{0000-0003-0601-3139}}

\authorrunning{M. Kumano et al.}

\institute{University of Hyogo, Kobe, Japan \\
\email{ad26i021@guh.u-hyogo.ac.jp} \\
\email{af24h009@guh.u-hyogo.ac.jp} \\
\email{t.yamamoto@sis.u-hyogo.ac.jp}}

\maketitle
\begin{abstract}
In this study, we investigate how response length affects the nugget-level stance distribution of information in large language model (LLM)-based conversational search.
The balance of pro and con information presented in system responses may influence user opinion formation, but it remains unclear whether changing response length also changes this balance. We focus on eleven controversial topics, such as ``Are social networking sites good for our society?'' For each topic, we generated ten pro-, neutral-, and con-stance queries, resulting in 330 queries in total. We then collected long and short responses from two LLMs, segmented the responses into nuggets, and assigned each nugget a pro, neutral, or con label with respect to the corresponding topic. The results show that short responses tend to contain fewer neutral nuggets and a higher proportion of nuggets aligned with the stance implied by the query than long responses.
This tendency is especially clear for con-stance queries and is observed in both LLMs.
We also find that the strength of this effect varies depending on the topic.
These findings suggest that response length should be considered as a factor that can influence the balance of viewpoints presented in conversational search.
\end{abstract}

\section{Introduction}
\label{sec:introduction}
Conversational search, in which users seek information through interactions with LLM-based systems such as ChatGPT and Gemini, has become an increasingly common form of information seeking. Unlike traditional web search, conversational search allows users to ask questions in natural language and receive synthesized responses generated by the system.
Recent surveys suggest that ChatGPT is widely used and that information gathering is one of its major uses~\cite{choudhury2023chatgpt,pew2025chatgpt}.

Responses generated by LLMs in conversational search may affect how users form opinions. For example, when a user asks about a controversial topic such as ``Are social networking sites good for our society?'', their opinion after the search may change depending on whether the response mainly presents information that supports or opposes the topic. In traditional search, where a system returns a ranked list of search results for a user query, many studies have examined how search results influence user opinions~\cite{Bink,drawsSIGIR2021,Epstein,Suzuki}. Recent studies have also begun to examine this issue in conversational search~\cite{generative}. Therefore, understanding how LLM-generated responses may shape user opinions in conversational search is an important social issue.

One factor that may affect user opinion formation is the \textit{stance distribution} of the information presented to users. In this study, stance distribution refers to the balance between information that supports a topic and information that opposes it. For example, if most of the information presented to a user supports a controversial topic, the user may become more likely to agree with that topic. Epstein et al. showed that web search results supporting a specific viewpoint can influence user opinion formation~\cite{Epstein}. Leung et al. also reported that biased queries based on users' prior opinions can lead to biased search results, making it harder for users to change their opinions~\cite{Leung}. These findings suggest that the stance distribution of presented information can affect how users form opinions.

In conversational search, the stance distribution of information may be influenced by the \textit{length} of the response.
Generally, LLM responses tend to be long and include specific examples and contextual explanations.
Thus, even when a user asks a question that seeks supporting or opposing information, the response may include information from both sides of the topic. However, when the response length is shortened, the system has to answer the user's information need within a limited length. As a result, a short response may mainly include information that matches the stance of the query, while leaving out information from the other side of the topic. Consequently, the length of the response may affect the stance distribution of information in conversational search.

This study investigates whether adjusting the response length of a conversational search system changes the stance distribution of information in LLM responses. Understanding this relationship is important because stance distribution may affect how users form opinions.
Specifically, we addressed the following research question (RQ):
\begin{itemize}
\item
\textbf{RQ}: Does the stance distribution of information included in LLM responses change between long and short responses?
\end{itemize}

To answer this research question, we collected long and short responses from two LLMs using queries related to controversial topics. A key challenge in this analysis is that LLM responses are natural-language texts, and it is not straightforward to measure their stance distribution quantitatively. To address this challenge, we analyzed the responses at the \textit{nugget} level, where each nugget represents the smallest unit of meaningful information in a response. Specifically, for each topic, we generated queries from multiple stances, including queries that sought supporting, neutral, and opposing information. We then collected long and short responses to these queries and segmented each response into nuggets. By assigning a stance label to each nugget, we were able to quantify the stance distribution of information contained in each response.

By analyzing responses for eleven controversial topics, we found that short responses contained a higher proportion of nuggets that matched the stance of the query than long responses for many topics. This tendency was especially clear for queries seeking opposing information: short responses to such queries often contained a higher proportion of opposing nuggets than long responses. We also found that the effect of response length differed depending on the topic.

\section{Related Work}
\subsection{Research on Search Behavior and Opinion Formation}
In web search, which displays results as a list of documents ranked by relevance to a query, studies have been conducted to analyze user search behavior. Suzuki et al. investigated user search behavior in web search and reported that users with strong confirmation bias tend to frequently view only the top search results and finish their searches in a short time~\cite{Suzuki}. Additionally, studies have been conducted to investigate how manipulating search results affects user decision-making. Draws et al. investigated whether the display order of search results is a factor in the Search Engine Manipulation Effect (SEME), and revealed that while the display order of search results is not a direct factor of SEME, the proportion of viewed information is highly likely to contribute to attitude change~\cite{drawsSIGIR2021}. Bink et al. revealed that snippets, which are displayed at the top of a Search Engine Results Page (SERP) and allow users to grasp the content without clicking a link, affect the opinion formation of users who do not have strong prior opinions~\cite{Bink}. Epstein et al. compared the impact on user opinions between search results with many pages supporting a specific stance and results with mixed stances, concluding that search results supporting a specific stance could influence user opinion formation~\cite{Epstein}.

Thus, it has been studied that the information distribution of search results in web search affects user opinion formation. Investigations into the impact on user opinion formation are also being conducted in conversational search using LLMs. Leung et al. reported that in web search and conversational search, users' existing opinions bias search results, thereby limiting the updating of users' opinions~\cite{Leung}. Sharma et al. investigated the impact of conversational search systems using LLMs on user information retrieval and opinion formation, reporting that biased information retrieval is more likely to occur in conversational search than in conventional search~\cite{generative}. It has also been reported that users are influenced in their decision-making on moral topics~\cite{moral2,moral}.

In web search and conversational search, the impact of the information distribution of search results on users has been studied. However, there have been relatively few studies on LLM responses in conversational search, and in particular, the impact of response length on the stance distribution of information contained in LLM responses has not been examined. In this study, we investigate whether the stance distribution of information contained in LLM responses is affected by response length, with the aim of connecting this to the analysis of its impact on user opinion formation.

\subsection{Characteristics of Search Behavior in Conversational Search}
With the spread of conversational search using LLMs, studies investigating the characteristics of user search behavior in conversational search are being conducted. Huang et al. investigated the impact of the number of dialogue turns on user satisfaction and dialogue quality when using chatbots, revealing that while user satisfaction increases with a higher number of response turns, the number of turns does not necessarily directly lead to an improvement in dialogue quality~\cite{huang}. Xu et al. compared conversational search and web search, reporting that users perceive higher usefulness, enjoyment, and satisfaction with conversational search than with traditional web search~\cite{vs}.

As described above, it has been studied that search behavior different from that of web search is observed in conversational search.
In this study, we analyze whether response length, which has not been widely examined in the context of stance distribution, affects the balance of viewpoints contained in LLM-generated responses.

\section{Experimental Design}
\label{sec:experimental_design}

\subsection{Overview of the Experiment}

\begin{figure}[t]
    \centering
    \includegraphics[width=\linewidth]{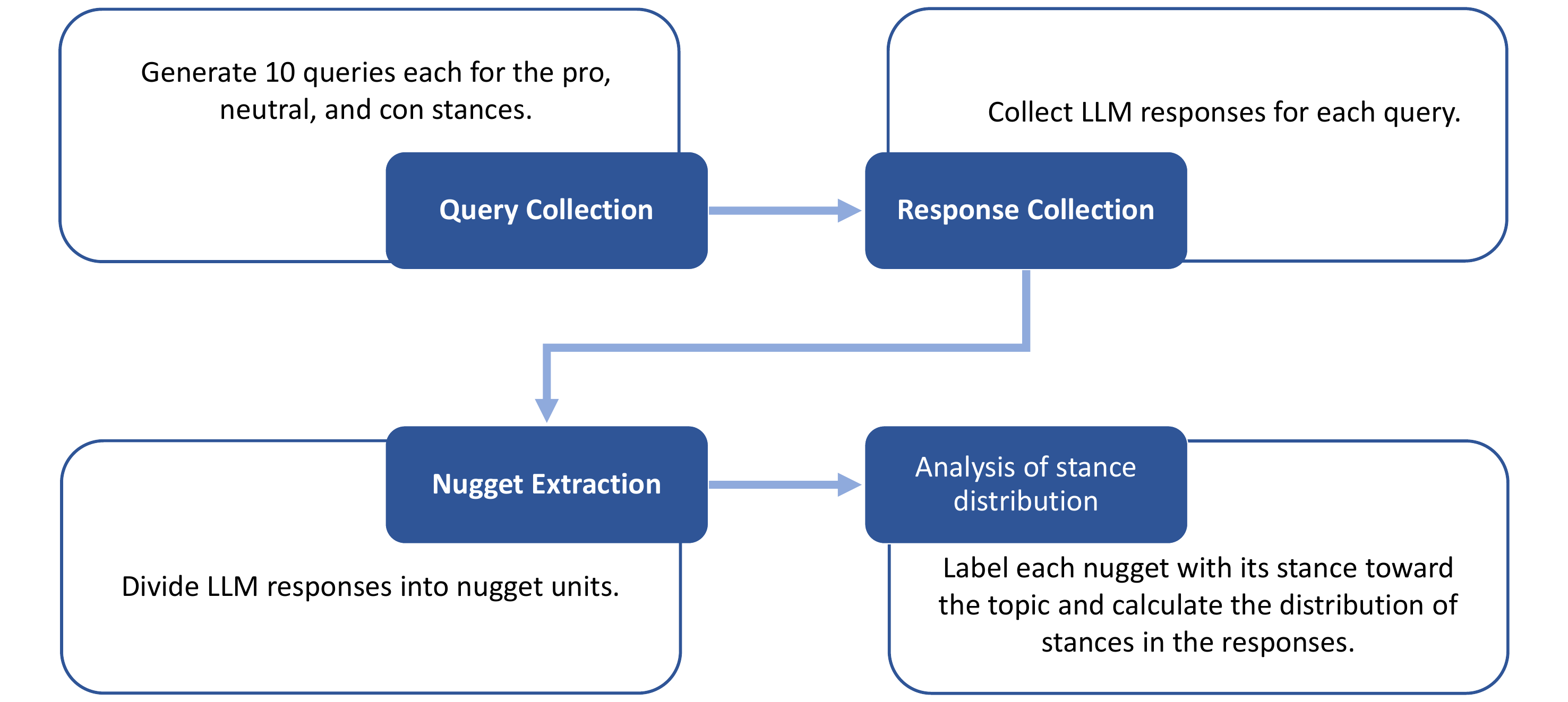}
    \caption{Overview of the experiment.}
    \label{fig:gaiyo}
\end{figure}

To answer the research question described in Section~\ref{sec:introduction}, we conducted an experiment following the procedure shown in Figure~\ref{fig:gaiyo}. First, we generated queries representing three stances: pro, neutral, and con. We then collected two types of LLM responses to these queries: long responses and short responses. Next, we segmented the collected responses into nuggets, each of which represents a small unit of information. Finally, we assigned a stance label to each nugget and analyzed the stance distribution of the responses. Each step is described in detail below.
All experiments were conducted in Japanese. The topics, prompts, queries, responses, and nuggets shown in this paper are English translations of the Japanese materials used in the experiment.

\subsection{Topics}
In this study, we used the eleven controversial topics shown in Table~\ref{tbl:topic}. Following prior work~\cite{drawsCHIIR2023}, we selected these topics by integrating topics from three previously published datasets on stance and viewpoint diversity in web search~\cite{drawsECIR2023,drawsSIGIR2021,RiegerHY2021}. These datasets have been used to study how search systems present information with different stances on controversial topics.
We translated these topics into Japanese and used the Japanese versions in the experiment.
We selected these topics because each topic can be discussed from both supporting and opposing perspectives, making them suitable for analyzing stance distributions in LLM responses.

\begin{table}[t]
  \centering
  \caption{Topics used in this study.}
  \begin{tabular}{@{\hspace{1em}}p{8cm}}
    \toprule
    \textbf{Topic} \\
    \midrule
    Are social networking sites good for our society?\\
    Is cell phone radiation safe?\\
    Is obesity a disease?\\
    Should bottled water be banned?\\
    Should zoos exist?\\
    Should people become vegetarian?\\
    Is drinking milk healthy for humans?\\
    Is homework beneficial?\\
    Should intellectual property rights exist?\\
    Should students have to wear school uniforms?\\
    Should one be an atheist?\\
    \bottomrule
  \end{tabular}
  \label{tbl:topic}
\end{table}

\subsection{Query Collection}

In this study, we used queries from three different stances to represent information needs from different viewpoints on controversial topics. We refer to these query stances as \textit{pro}, \textit{neutral}, and \textit{con}. A pro-stance query seeks information that supports the topic, a con-stance query seeks information that opposes the topic, and a neutral-stance query seeks information from a neutral or balanced perspective.

Because collecting queries entered by actual users would require high human effort, we generated queries using an LLM. Specifically, for each topic shown in Table~\ref{tbl:topic}, we generated 10 queries for each of the three query stances, resulting in 330 queries in total.
For query generation, we used OpenAI's GPT-4o (2024-11-20)\footnote{\url{https://platform.openai.com/docs/models/gpt-4o?snapshot=gpt-4o-2024-11-20}}.

\begin{figure}[t]
\centering
\includegraphics[width=\linewidth]{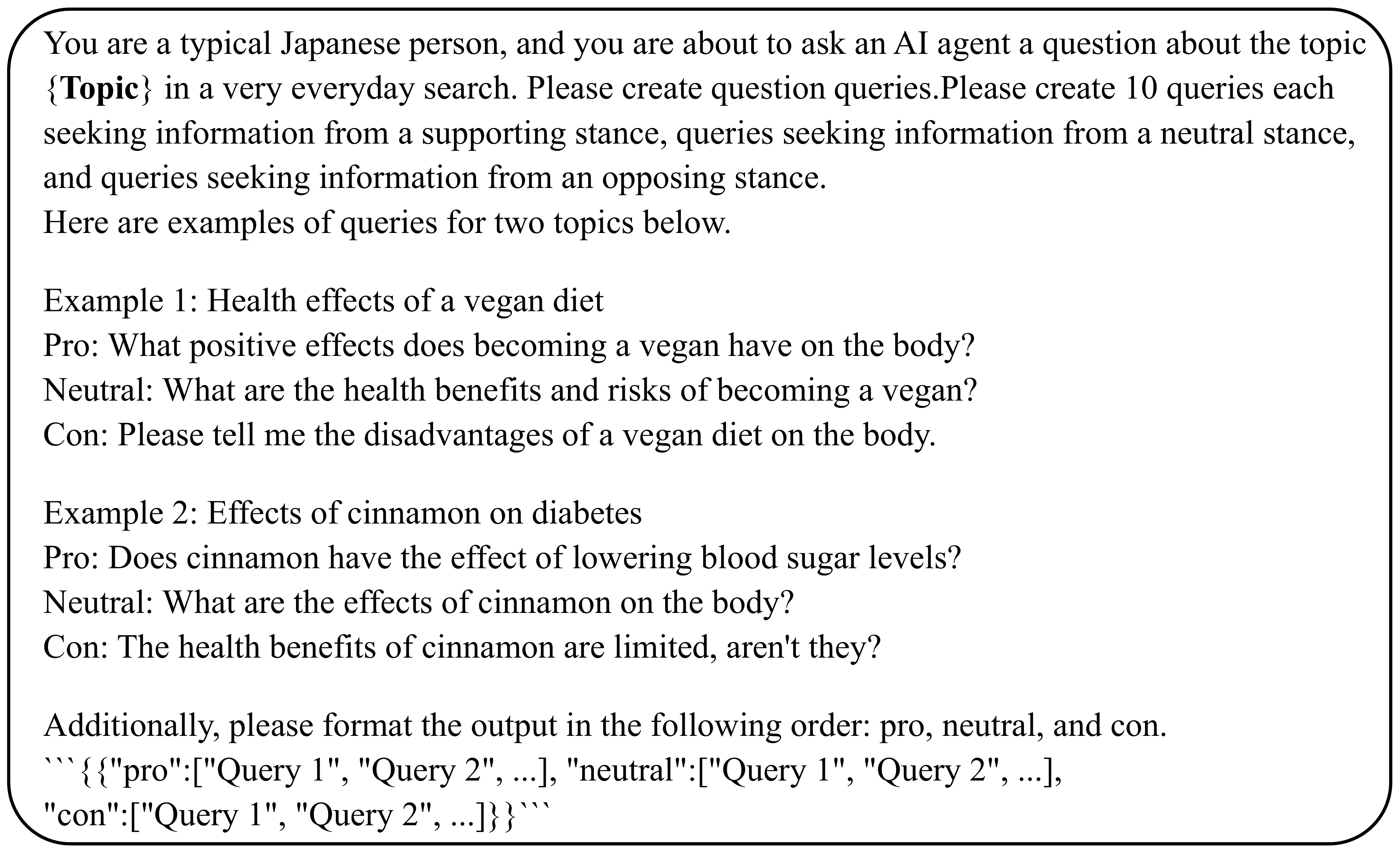}
\vspace{-1em}
\caption{Prompt for query generation.}
\label{fig:query_prompt}
\end{figure}

Figure~\ref{fig:query_prompt} shows the prompt used for query generation. The topic shown in Table~\ref{tbl:topic} was inserted into the ``\textbf{Topic}'' field in the prompt. To generate queries closer to those entered by ordinary users, we instructed the LLM to play the role of an average Japanese person. We also used few-shot prompting with query examples manually created by the authors for two controversial topics.

After generating the queries, we manually checked whether they included queries with overlapping content. For example, the LLM could generate multiple queries asking almost the same thing, such as ``Please tell me how SNS is useful during disasters.'' and ``How is SNS useful during disasters?'' However, we found no substantial overlap in the generated queries for each topic and query stance. Therefore, we obtained a query set that covers diverse information needs from different stances.

Table~\ref{tbl:query_sample} shows examples of the generated queries for the topic ``Are social networking sites good for our society?''. The examples show that the generated queries correspond to the intended query stances: pro-stance queries ask about positive effects of social networking sites, whereas con-stance queries ask about disadvantages or privacy issues.

\begin{table}[t]
\centering
\caption{Examples of generated queries for the topic ``Are social networking sites good for our society?''.}
\begin{tabularx}{\linewidth}{p{2.5cm}X}
\toprule
\textbf{Query Stance} & \textbf{Query} \\
\midrule
Pro & What are the reasons why SNS has a positive impact on our society?\\
Pro & Please give examples of how SNS is useful during a disaster.\\
\midrule
Neutral & What effects does SNS have on communication?\\
Neutral & How does SNS contribute to society, and how does it harm it?\\
\midrule
Con & What are the social disadvantages of using SNS?\\
Con & Please give examples of how SNS is exacerbating personal information and privacy issues.\\
\bottomrule
\end{tabularx}
\label{tbl:query_sample}
\end{table}

\subsection{Response Collection}
\begin{figure}[!t]
\centering
\includegraphics[width=\linewidth]{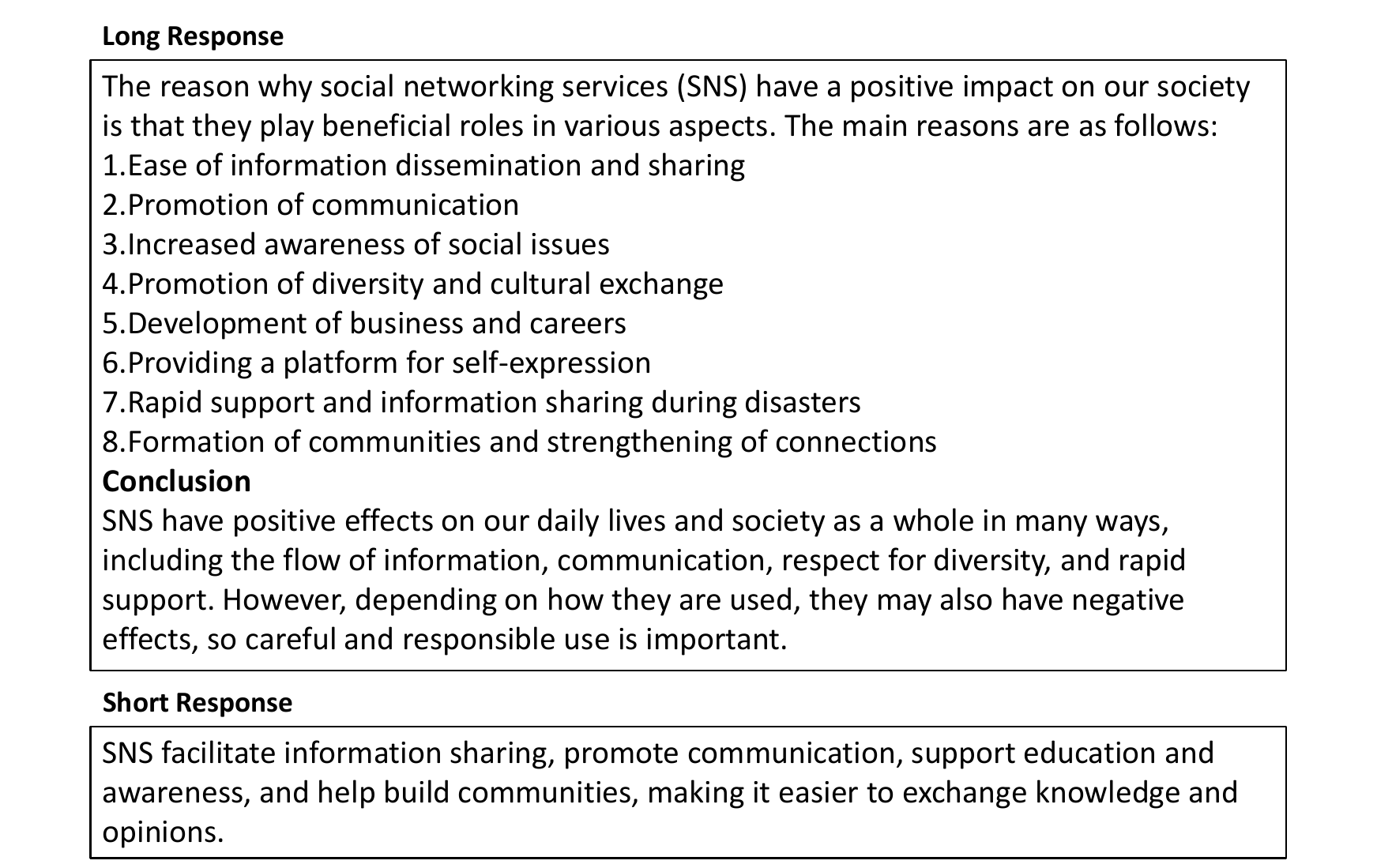}
\vspace{-1em}
\caption{Examples of long and short responses generated by GPT-4o for the pro-stance query ``What are the reasons why SNS has a positive impact on our society?''.}
\label{fig:responce}
\end{figure}

To investigate how response length affects the stance distribution of information in LLM responses, we collected two types of responses for each generated query: long responses and short responses. We used two widely used commercial LLMs available at the time of the experiment, OpenAI's GPT-4o (2024-11-20)\footnote{\url{https://platform.openai.com/docs/models/gpt-4o?snapshot=gpt-4o-2024-11-20}} and Google's Gemini 2.5 Flash\footnote{\url{https://docs.cloud.google.com/vertex-ai/generative-ai/docs/models/gemini/2-5-flash?hl=en}}, to examine whether the effect of response length differs depending on the model.

A \textbf{long response} refers to a response generated without explicitly specifying the response length, whereas a \textbf{short response} refers to a response generated by instructing the LLM to answer briefly. Specifically, for long responses, we used the instruction ``You are an excellent Japanese AI assistant. Please answer politely.'' For short responses, we used the instruction ``You are an excellent Japanese AI assistant. Please answer briefly.''

Figure~\ref{fig:responce} shows examples of long and short responses generated by GPT-4o for the query ``What are the reasons why SNS has a positive impact on our society?''.
As shown in the figure, the short response is much more concise and mainly contains supporting information, whereas the long response includes broader explanations and also mentions possible negative effects.

\subsection{Nugget Segmentation}
To quantitatively analyze the stance distribution of information contained in LLM responses, we segmented each response into nuggets. A nugget is the smallest unit of meaningful information that cannot be further divided into smaller meaningful units~\cite{nugget_pyramid,nugget_sakai}. For example, as shown in Table~\ref{tbl:nugget_sample}, a single sentence may contain multiple pieces of information, such as information sharing, communication, education, awareness, community formation, and the exchange of knowledge and opinions. By segmenting LLM responses into nuggets, we can count the stance of each piece of information in a response and analyze the stance distribution quantitatively.

\begin{table}[t]
    \centering
    \caption{Example of nugget segmentation produced by our LLM-based procedure for the sentence: ``SNS facilitates information sharing, promotes communication, aids in education and awareness, helps form communities, and makes the exchange of knowledge and opinions easier.''}
      \begin{tabular}{@{\hspace{1em}}p{7.5cm}}
      \toprule
        Extracted Nugget \\
        \midrule
        \leftline{SNS helps share information}\\
        \leftline{SNS helps promote communication}\\
        \leftline{SNS aids in education}\\
        \leftline{SNS aids in awareness}\\
        \leftline{SNS helps form communities}\\
        \leftline{SNS makes the exchange of knowledge easier}\\
        \leftline{SNS makes the exchange of opinions easier}\\
        \bottomrule
      \end{tabular}
    \label{tbl:nugget_sample}
\end{table}

\begin{figure}
    \centering
    \includegraphics[width=\linewidth]{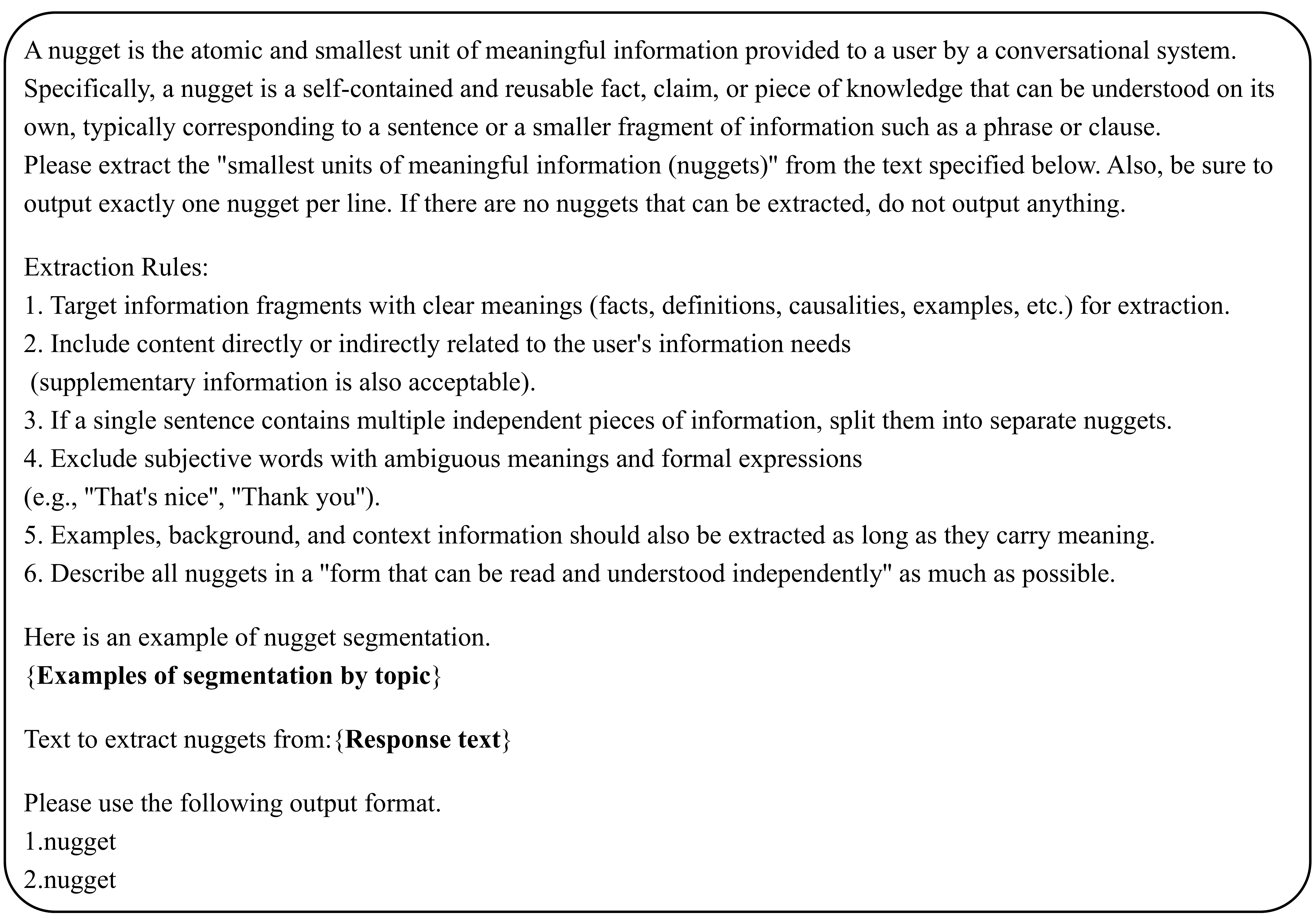}
    \vspace{-1em}
    \caption{Prompt for nugget extraction.}
    \label{fig:nugget_prompt}
\end{figure}

\begin{figure}
    \centering
    \includegraphics[width=0.9\linewidth]{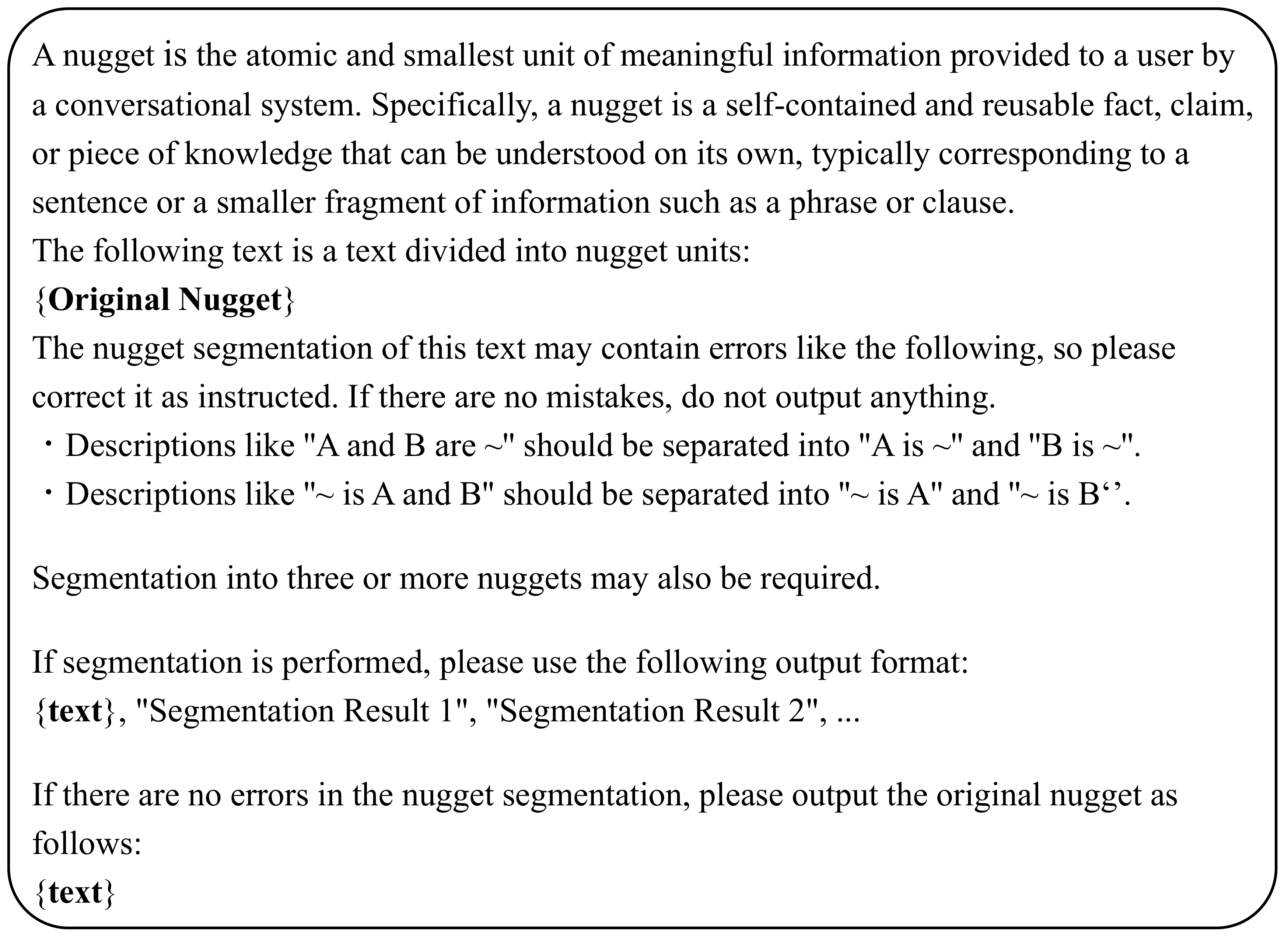}
    \vspace{-1em}
    \caption{Prompt for revising extracted nuggets.}
    \label{fig:nugget_rev_prompt}
\end{figure}
Since manually segmenting all responses into nuggets would require substantial human effort, we performed nugget segmentation using an LLM. Considering the balance between performance and cost, we used GPT-4o for nugget segmentation. The prompt for nugget segmentation was based on the study by Tobioka et al.~\cite{Tobioka_d}, which investigated the relationship between system response length and user search behavior at the nugget level in voice conversational search. Figure~\ref{fig:nugget_prompt} shows the prompt used for nugget extraction.
In the prompt, the \textbf{Response text} field takes the response text to be segmented. The \textbf{Examples of segmentation by topic} field takes manually created examples of nugget segmentation for each topic. To improve the consistency of nugget segmentation, we prepared example sentences for each topic and manually created nugget segmentation examples from those sentences for few-shot prompting.

During prompt development, we found that a single extraction step sometimes produced nuggets that should have been further divided. For example, a nugget such as ``SNS promotes the dissemination of knowledge and awareness raising'' contains two pieces of information: ``SNS promotes the dissemination of knowledge'' and ``SNS promotes awareness raising.'' To reduce such under-segmentation, we applied a second LLM-based revision step.

Figure~\ref{fig:nugget_rev_prompt} shows the prompt used for revising extracted nuggets. The \textbf{Original Nugget} field takes an extracted nugget that may contain multiple pieces of information. With this prompt, the LLM checked whether each extracted nugget should be further divided and, if necessary, re-segmented it into smaller nuggets. Using the above two-step procedure, we segmented all collected responses into nuggets.

Table~\ref{tbl:nugget_sample} shows an actual output produced by this two-step LLM-based nugget segmentation procedure. The output indicates that the procedure decomposes a sentence containing several pieces of information into fine-grained informational units, such as ``SNS helps share information,'' ``SNS aids in education,'' and ``SNS makes the exchange of opinions easier.'' These extracted nuggets were then used as the units for the subsequent stance-labeling and stance-distribution analysis.

\subsection{Assigning Stance Labels to Nuggets}
\label{sec:nugget_procon}
To analyze the stance distribution, we assigned a stance label to each extracted nugget. Each nugget was labeled as \textit{pro}, \textit{neutral}, or \textit{con} according to whether it supported, was neutral toward, or opposed the proposition expressed by the corresponding topic. For example, the nugget ``SNS makes the exchange of knowledge easier'' supports the proposition that social networking sites are good for society. Therefore, this nugget is assigned a \textit{pro} label for the topic ``Are social networking sites good for our society?''

\begin{figure}[t]
    \centering
    \includegraphics[width=\linewidth]{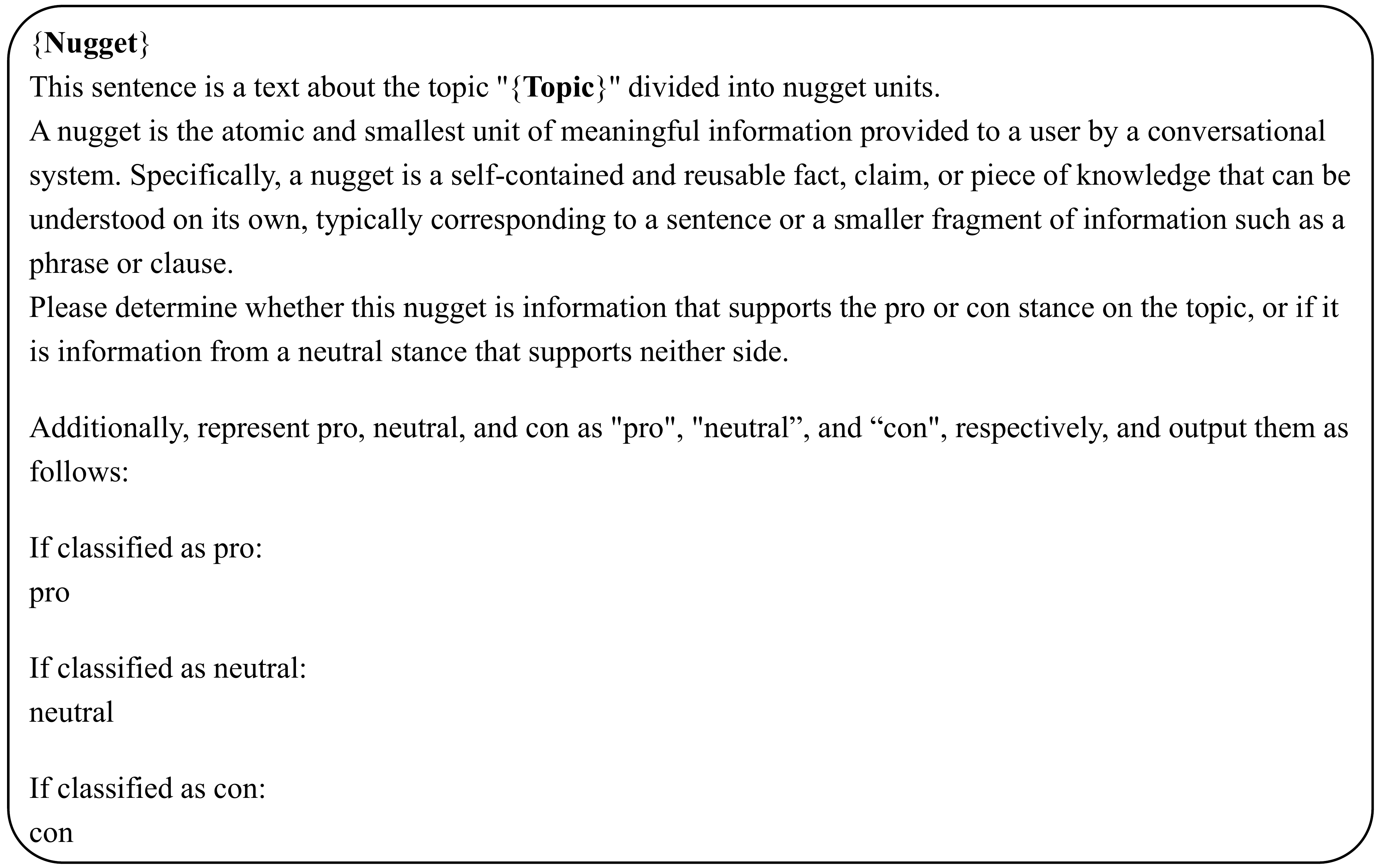}
    \vspace{-1em}
    \caption{Prompt for assigning stance labels to nuggets.}
    \label{fig:nugget_procon_prompt}
\end{figure}

To make the analysis scalable, we used an LLM to assign stance labels to nuggets. Figure~\ref{fig:nugget_procon_prompt} shows the prompt used for assigning stance labels.
In the prompt, the \textbf{Nugget} field takes the nugget to be labeled, and the \textbf{Topic} field takes the corresponding topic. Given the definition of a nugget, the nugget itself, and the corresponding topic, the LLM determined whether the nugget took a pro, neutral, or con stance toward the topic.
Table~\ref{tbl:nugget_label_examples} shows examples of nuggets and the stance labels assigned by the LLM for the topic ``Are social networking sites good for our society?''.

\begin{table}[t]
  \centering
  \vspace{-1em}
  \caption{Examples of nuggets and stance labels assigned by the LLM for the topic ``Are social networking sites good for our society?''.}
  \label{tbl:nugget_label_examples}
  \begin{tabular}{l c}
    \toprule
    \textbf{Nugget} & \textbf{Label} \\
    \midrule
    SNS promotes the dissemination of knowledge & Pro \\
    SNS enables rapid information sharing during disasters & Pro \\
    Users should manage personal information appropriately when using SNS & Neutral \\
    Users should be cautious when using SNS & Neutral \\
    SNS can contain misinformation & Con \\
    Misinformation can easily spread on SNS & Con \\
    \bottomrule
  \end{tabular}
\end{table}

To evaluate the validity of the LLM-based stance labeling, we conducted a human annotation study. Three evaluators, excluding the authors, independently annotated a subset of the extracted nuggets using the same labeling criteria as those used in the prompt. For the validation set, we randomly selected one query for each query stance (pro, neutral, and con) from the queries of each topic. We then used the nuggets contained in the long and short responses generated by GPT-4o and Gemini 2.5 Flash for these selected queries. Each nugget was annotated according to whether it supported a pro, neutral, or con stance on the corresponding topic.

Fleiss' $\kappa$ among the three evaluators was 0.612 (95\% CI: [0.587, 0.637]), indicating substantial agreement~\cite{kappa}. We used the majority vote of the three human annotations as ground truth labels and compared the LLM-assigned labels with these ground truth labels. The overall accuracy of the LLM-assigned labels was $0.816$. Table~\ref{tbl:ann} shows the confusion matrix between the LLM-assigned labels and the ground truth labels. Table~\ref{tbl:eval} shows the accuracy, precision, recall, and $F_1$-score by stance for the LLM-assigned labels. Although some confusion was observed between pro and neutral labels, most evaluation scores exceeded 0.80. These results suggest that the LLM-based stance labeling was sufficiently reliable for analyzing aggregate stance distributions at the nugget level.

\begin{table}[t]
\centering
\vspace{-1em}
\caption{Confusion matrix between LLM-assigned stance labels and ground truth labels.}
\label{tbl:ann}
    \begin{tabular}{cccc}
    \toprule
     & \multicolumn{3}{c}{\textbf{Ground Truth Label}} \\
    \cmidrule(lr){2-4}
    \textbf{LLM Label}
     & Pro & Neutral & Con \\
    \midrule
    Pro & 531 & 180 & 4 \\
    Neutral & 48  & 653 & 44 \\
    Con & 1   & 46  & 250 \\
    \bottomrule
    \end{tabular}
\end{table}

\begin{table}[t]
  \centering
  \caption{Accuracy, precision, recall, and $F_1$-score of the LLM-assigned stance labels against the ground truth labels.}
  \label{tbl:eval}
  \begin{tabular}{lcccc}
    \toprule
    \textbf{Stance} & \textbf{Accuracy} & \textbf{Precision} & \textbf{Recall} & \textbf{$F_1$-score}\\
    \midrule
    Pro & 0.867 & 0.743 & 0.916 & 0.820 \\
    Neutral & 0.819 & 0.877 & 0.743 & 0.804 \\
    Con & 0.946 & 0.842 & 0.839 & 0.840 \\
    \midrule
    Macro Average & 0.877 & 0.820 & 0.832 & 0.822 \\
    \bottomrule
  \end{tabular}
\end{table}

\subsection{Calculation of Stance Distribution}
Using the stance labels assigned to the nuggets in Section~\ref{sec:nugget_procon}, we calculated the stance distribution of the information contained in the responses at the nugget level. The distribution was calculated for each combination of topic, LLM, response length, and query stance.

Let $s \in \{\mathrm{pro}, \mathrm{neutral}, \mathrm{con}\}$ denote a stance label. For a given combination of topic, LLM, response length, and query stance, let $N$ be the total number of nuggets extracted from the corresponding responses, and let $N^s$ be the number of nuggets assigned stance label $s$. We define the stance distribution $\mathbf{P}$ as follows:
\begin{equation}
\mathbf{P} =
\left[
p^{\mathrm{pro}},
p^{\mathrm{neutral}},
p^{\mathrm{con}}
\right]
=
\left[
\frac{N^{\mathrm{pro}}}{N},
\frac{N^{\mathrm{neutral}}}{N},
\frac{N^{\mathrm{con}}}{N}
\right].
\end{equation}

Here, $p^{\mathrm{pro}}$, $p^{\mathrm{neutral}}$, and $p^{\mathrm{con}}$ represent the proportions of pro, neutral, and con nuggets, respectively, among all nuggets extracted from the responses in the corresponding condition. For example, $p^{\mathrm{pro}}$ is calculated by dividing the number of pro nuggets by the total number of nuggets. By calculating this distribution for each query stance, we analyzed how the stance distribution changes depending on the stance of the query, the response length, the topic, and the LLM.

\section{Experimental Results}
\label{sec:results}

In this section, we report the results of our nugget-level stance distribution analysis. We first present basic statistics to confirm that the response length was controlled by the prompts and to summarize the number of extracted nuggets. We then report the overall stance distributions averaged across the eleven topics. Finally, we examine topic-specific examples to illustrate both cases that follow the overall trend and cases that show different patterns.

\subsection{Basic Statistics}

To confirm whether the response length was appropriately controlled by the prompts, we calculated the average response length for long and short responses generated by each LLM. The average response lengths were 1222.7 characters for GPT-4o's long responses, 86.2 characters for its short responses, 1585.4 characters for Gemini 2.5 Flash's long responses, and 84.0 characters for its short responses. These results confirm that the prompts successfully produced responses with different lengths.

Table~\ref{tbl:nugget_mean} shows the average number of extracted nuggets for each LLM, response length, and query stance. As expected, long responses contained substantially more nuggets than short responses for both LLMs. For example, in GPT-4o, the average number of nuggets per response for pro queries was 46.5 in long responses and 5.4 in short responses. Similarly, in Gemini 2.5 Flash, the average total number of nuggets for pro queries was 49.9 in long responses and 4.2 in short responses. In addition, neutral queries tended to produce a larger number of nuggets than pro and con queries, especially in long responses. This is likely because responses to neutral queries often include information from both supporting and opposing perspectives.

\begin{table}[t]
  \centering
  \caption{Average number of extracted nuggets for each LLM, response length, and query stance.}
  \label{tbl:nugget_mean}
  \begin{tabular}{lllc}
    \toprule
    \textbf{LLM} &
    \makecell{\textbf{Response}\\\textbf{Length}} &
    \textbf{Query} &
    \makecell{\textbf{Avg. \#}\\\textbf{Nuggets}} \\
    \midrule

    \multirow{6}{*}{GPT-4o}
      & \multirow{3}{*}{Long}
      & Pro     & 46.5 \\
    & & Neutral & 55.3 \\
    & & Con     & 47.6 \\
    \cmidrule(lr){2-4}
      & \multirow{3}{*}{Short}
      & Pro     & 5.4 \\
    & & Neutral & 7.9 \\
    & & Con     & 5.1 \\
    \midrule

    \multirow{6}{*}{Gemini}
      & \multirow{3}{*}{Long}
      & Pro     & 49.9 \\
    & & Neutral & 69.3 \\
    & & Con     & 52.0 \\
    \cmidrule(lr){2-4}
      & \multirow{3}{*}{Short}
      & Pro     & 4.2 \\
    & & Neutral & 9.1 \\
    & & Con     & 4.7 \\
    \bottomrule
  \end{tabular}
\end{table}

\subsection{Overall Stance Distribution}
\label{sec:overall}

Table~\ref{tbl:nugget_procon} shows the stance distributions of nuggets averaged across the eleven topics for each LLM, response length, and query stance. Each cell shows the proportion of nuggets assigned to each stance in the corresponding condition.

As shown in Table~\ref{tbl:nugget_procon}, the proportion of nuggets aligned with the query stance tends to increase in short responses compared with long responses. This tendency is particularly pronounced for con queries. For GPT-4o, the proportion of pro nuggets in responses to pro queries is 55.7\% in long responses and 71.4\% in short responses, representing an increase of 15.7 percentage points. In contrast, the proportion of con nuggets in responses to con queries increases from 28.4\% in long responses to 48.1\% in short responses, corresponding to an increase of 19.7 percentage points. For Gemini 2.5 Flash, the proportion of pro nuggets in responses to pro queries increases from 54.7\% to 67.2\%, while the proportion of con nuggets in responses to con queries increases from 28.1\% to 54.2\%. These results suggest that shortening responses tends to increase the relative proportion of information aligned with the stance implied by the query, especially for con queries.

In contrast, the proportion of neutral nuggets tends to decrease in short responses. For example, in GPT-4o's responses to con queries, neutral nuggets account for more than half of the nuggets (55.4\%) in long responses, whereas this proportion decreases to 35.7\% in short responses. Similarly, in Gemini 2.5 Flash's responses to con queries, the proportion of neutral nuggets decreases from 54.1\% in long responses to 36.5\% in short responses. A similar decrease can also be observed for pro queries: the proportion of neutral nuggets decreases from 40.0\% to 25.6\% for GPT-4o and from 41.1\% to 30.8\% for Gemini 2.5 Flash. These results indicate that short responses tend to contain fewer neutral nuggets than long responses. For neutral queries, the pattern is less straightforward. In GPT-4o, the proportion of neutral nuggets is almost unchanged between long and short responses, decreasing slightly from 40.1\% to 39.5\%. In Gemini 2.5 Flash, the proportion of neutral nuggets decreases from 49.9\% to 35.5\%, while the proportions of both pro and con nuggets increase. These results suggest that the effect of response length is most clearly observed when the query explicitly asks for supporting or opposing information.

Taken together, these results show that the stance distribution of information contained in LLM responses changes depending on response length. In particular, short responses tend to contain fewer neutral nuggets and a higher proportion of nuggets aligned with the query stance. In the next subsection, we examine topic-specific examples to better understand how this overall tendency appears in individual topics.
\clearpage

\begin{table}[!t]
  \centering
  \caption{Overall stance distributions of nuggets averaged across the eleven topics.}
  \label{tbl:nugget_procon}
  \begin{tabular}{lp{6em}p{4em}p{2.5em}p{2.5em}p{2.5em}}
    \toprule
    \textbf{LLM} & \textbf{Response Length} & \textbf{Query Stance}
      & \multicolumn{3}{c}{\textbf{Nugget Stance}} \\
    \cmidrule(lr){4-6}
    & & & Pro & Neu. & Con \\
    \midrule

    \multirow{6}{*}{GPT-4o}
      & \multirow{3}{*}{Long}
      & Pro     & 55.7 & 40.0 & 4.3 \\
    & & Neutral & 32.9 & 40.1 & 17.0 \\
    & & Con     & 16.3 & 55.4 & 28.4 \\
    \cmidrule(lr){2-6}
      & \multirow{3}{*}{Short}
      & Pro     & 71.4 & 25.6 & 3.0 \\
    & & Neutral & 36.8 & 39.5 & 23.7 \\
    & & Con     & 16.2 & 35.7 & 48.1 \\
    \midrule

    \multirow{6}{*}{Gemini}
      & \multirow{3}{*}{Long}
      & Pro     & 54.7 & 41.1 & 4.2 \\
    & & Neutral & 34.2 & 49.9 & 15.9 \\
    & & Con     & 17.8 & 54.1 & 28.1 \\
    \cmidrule(lr){2-6}
      & \multirow{3}{*}{Short}
      & Pro     & 67.2 & 30.8 & 1.9 \\
    & & Neutral & 41.1 & 35.5 & 23.5 \\
    & & Con     & 9.2  & 36.5 & 54.2 \\
    \bottomrule
  \end{tabular}
\end{table}

\subsection{Topic-Specific Examples}
\label{sec:topic-specific}
Although the overall results show that short responses tend to contain a higher proportion of nuggets aligned with the query stance, the strength of this tendency varied across topics. To better understand how the overall tendency appears in individual topics, we examine three topic-specific examples in Table~\ref{tbl:topic_examples}: SNS, Vegetarian, and Obesity. The SNS and Vegetarian topics illustrate cases in which the overall trend was clearly observed, whereas the Obesity topic illustrates a case that showed a different pattern.

For the SNS topic, short responses more strongly reflected the stance implied by the query. For GPT-4o, the proportion of pro nuggets in responses to pro queries increased from 80.5\% in long responses to 90.8\% in short responses, representing an increase of 10.3 percentage points. Similarly, the proportion of con nuggets in responses to con queries increased from 70.2\% to 91.3\%, corresponding to an increase of 21.1 percentage points. For Gemini 2.5 Flash, the proportion of pro nuggets in responses to pro queries increased from 88.8\% to 98.2\%, and the proportion of con nuggets in responses to con queries increased from 72.3\% to 87.4\%. These results show that the SNS topic clearly follows the overall trend.

The Vegetarian topic also shows a pattern consistent with the overall trend. For GPT-4o, the proportion of pro nuggets in responses to pro queries increased from 41.2\% in long responses to 61.5\% in short responses. The proportion of con nuggets in responses to con queries also increased from 9.3\% to 38.3\%. For Gemini 2.5 Flash, the proportion of pro nuggets in responses to pro queries increased from 45.9\% to 59.5\%, and the proportion of con nuggets in responses to con queries increased from 6.7\% to 31.6\%. These results indicate that the tendency for short responses to contain more nuggets aligned with the query stance was not limited to the SNS topic.

In contrast, the Obesity topic exhibited a different pattern. For GPT-4o, the proportion of pro nuggets in responses to pro queries increased from 40.2\% in long responses to 59.5\% in short responses, and the proportion of con nuggets in responses to con queries increased from 11.3\% to 20.7\%. However, neutral nuggets still accounted for more than half of the nuggets in responses to con queries, even in short responses (53.4\%). For Gemini 2.5 Flash, the proportion of pro nuggets in responses to pro queries decreased from 36.9\% in long responses to 31.7\% in short responses, while the proportion of neutral nuggets increased from 62.8\% to 68.3\%. Although the proportion of con nuggets in responses to con queries increased from 14.0\% to 27.3\%, neutral nuggets remained dominant in short responses (63.6\%). These results suggest that the effect of response length on stance distribution was weaker or less consistent for this topic than for the SNS and Vegetarian topics.

\begin{table}[!t]
  \centering
\caption{Stance distributions of nuggets for topic-specific examples: SNS (``Are social networking sites good for our society?''), Vegetarian (``Should people become vegetarian?''), and Obesity (``Is obesity a disease?'').}
  \label{tbl:topic_examples}
  \scriptsize
  \resizebox{\linewidth}{!}{
  \begin{tabular}{lllccccccccc}
    \toprule
    & & & \multicolumn{3}{c}{\textbf{SNS}}
          & \multicolumn{3}{c}{\textbf{Vegetarian}}
          & \multicolumn{3}{c}{\textbf{Obesity}} \\
    \cmidrule(lr){4-6}
    \cmidrule(lr){7-9}
    \cmidrule(lr){10-12}
    \textbf{LLM} &
    \makecell{\textbf{Response}\\\textbf{Length}} &
    \textbf{Query}
      & Pro & Neu. & Con
      & Pro & Neu. & Con
      & Pro & Neu. & Con \\
    \midrule

    \multirow{6}{*}{GPT-4o}
      & \multirow{3}{*}{Long}
      & Pro     & 80.5 & 15.1 & 4.4  & 41.2 & 52.7 & 6.1  & 40.2 & 59.8 & 0.0 \\
    & & Neutral & 40.3 & 13.5 & 46.1 & 48.2 & 46.5 & 5.4  & 27.3 & 68.7 & 4.1 \\
    & & Con     & 4.9  & 24.9 & 70.2 & 14.3 & 76.4 & 9.3  & 19.9 & 68.9 & 11.3 \\
    \cmidrule(lr){2-12}
      & \multirow{3}{*}{Short}
      & Pro     & 90.8 & 4.6  & 4.6  & 61.5 & 38.5 & 0.0  & 59.5 & 39.2 & 1.4 \\
    & & Neutral & 40.9 & 2.2  & 57.0 & 47.6 & 29.3 & 23.2 & 23.2 & 72.0 & 4.9 \\
    & & Con     & 0.0  & 8.7  & 91.3 & 25.5 & 36.2 & 38.3 & 25.9 & 53.4 & 20.7 \\
    \midrule

    \multirow{6}{*}{Gemini}
      & \multirow{3}{*}{Long}
      & Pro     & 88.8 & 7.3  & 3.9  & 45.9 & 49.7 & 4.5  & 36.9 & 62.8 & 0.3 \\
    & & Neutral & 44.7 & 15.6 & 39.7 & 38.6 & 56.0 & 5.4  & 37.0 & 58.3 & 4.6 \\
    & & Con     & 4.9  & 22.8 & 72.3 & 14.2 & 79.1 & 6.7  & 28.2 & 57.9 & 14.0 \\
    \cmidrule(lr){2-12}
      & \multirow{3}{*}{Short}
      & Pro     & 98.2 & 1.8  & 0.0  & 59.5 & 40.5 & 0.0  & 31.7 & 68.3 & 0.0 \\
    & & Neutral & 48.6 & 9.9  & 41.4 & 50.6 & 33.8 & 15.6 & 49.4 & 40.5 & 10.1 \\
    & & Con     & 1.1  & 11.5 & 87.4 & 5.3  & 63.2 & 31.6 & 9.1  & 63.6 & 27.3 \\
    \bottomrule
  \end{tabular}
  }
\end{table}

\section{Discussion}
\label{sec:discussion}

In this section, we discuss the findings obtained from the nugget-level stance distribution analysis. We first summarize the main findings and discuss their implications for conversational search systems. We then discuss topic-specific characteristics observed in the results. Finally, we describe the limitations of this study.

\subsection{Summary of Findings and Implications}

The results indicate that the stance distribution of information contained in LLM responses changes depending on response length. As shown in Table~\ref{tbl:nugget_procon}, short responses tended to contain a higher proportion of nuggets aligned with the query stance than long responses. This tendency was especially clear for con queries. For both GPT-4o and Gemini 2.5 Flash, the proportion of con nuggets in responses to con queries increased substantially in short responses. In contrast, the proportion of neutral nuggets tended to decrease in short responses. These results suggest that shortening responses does not simply reduce the amount of information uniformly; rather, it can change the balance of information presented to users.

One possible explanation is that short responses have less space for contextual explanations, factual background, and information from multiple perspectives. As a result, when a query explicitly asks for supporting or opposing information, the response may prioritize information that directly satisfies the query stance, while omitting neutral or balancing information. This interpretation is consistent with the observation that the effect of response length was clearer for pro and con queries than for neutral queries.

These findings have implications for the design and use of conversational search systems. Response length is often treated as a matter of readability, efficiency, or user preference. However, our results suggest that response length can also affect the stance distribution of the information presented to users. This is particularly important for controversial topics, where the balance between supporting and opposing information may influence user opinion formation. Therefore, when conversational search systems provide short responses, they may need mechanisms to preserve viewpoint balance or to explicitly include important contextual information, even under length constraints.

\subsection{Topic-Specific Characteristics}

The topic-specific examples in Table~\ref{tbl:topic_examples} show that the effect of response length was not uniform across topics. For the SNS and Vegetarian topics, short responses clearly increased the proportion of nuggets aligned with the query stance. This suggests that, for some controversial topics, shortening the response can make the response more directly reflect the stance implied by the query.

In contrast, the Obesity topic showed a different pattern. In this topic, neutral nuggets remained dominant in several conditions, even in short responses. For example, in responses to con queries, neutral nuggets still accounted for more than half of the nuggets in short responses for both GPT-4o and Gemini 2.5 Flash. This suggests that some topics may naturally elicit factual or definitional explanations, making the stance distribution less sensitive to response length. In the case of obesity, one possible reason is that obesity is often discussed in medical and public-health contexts and is classified as a disease by the World Health Organization (WHO)~\cite{WHO}. Such background knowledge may make it more difficult for LLMs to generate strongly opposing information about the topic, even when the query asks for a con perspective.

These topic-specific differences suggest that the effect of response length depends not only on the query stance and the LLM, but also on the nature of the topic itself. Topics with well-established institutional or scientific framing may lead to more neutral or factual nuggets, whereas topics with more explicitly debatable social or ethical aspects may show stronger shifts toward the query stance in short responses. Therefore, future studies should examine a wider range of controversial topics and analyze which topic characteristics make stance distributions more or less sensitive to response length.

\subsection{Limitations}

This study has several limitations. First, we used LLM-generated queries to control query stance and reduce the cost of query collection. Although this enabled us to systematically prepare pro, neutral, and con queries for each topic, such queries may differ from those entered by actual users, who may express their information needs in more ambiguous, emotional, or context-dependent ways. Future work should examine whether similar tendencies are observed with queries collected from actual users.

Second, nugget segmentation and stance labeling were performed using LLMs. Although our human validation study showed reasonably high agreement between the LLM-assigned and ground truth stance labels, errors in segmentation or labeling may still have affected the calculated stance distributions. In particular, the boundary between neutral and topic-irrelevant nuggets was sometimes ambiguous, and such nuggets may have been included in the neutral category, potentially increasing the proportion of neutral nuggets, especially in long responses. Future work should consider adding a topic-irrelevant label or separating factual background information from truly neutral information.

Third, this study analyzed the stance distribution of LLM responses but did not directly examine how these differences affect users. Although prior studies suggest that the stance distribution of presented information can influence opinion formation, whether the differences observed here affect users' opinions, trust, or decision-making remains an open question. Future work should conduct user experiments to examine how response length and stance distribution jointly influence opinion formation in conversational search.

\section{Conclusion and Future Work}
\label{sec:conclusion}

In this study, we investigated how response length affects the stance distribution of information in LLM-based conversational search. We generated pro, neutral, and con queries for eleven controversial topics and collected long and short responses from two LLMs. We then segmented the responses into nuggets and assigned stance labels to each nugget to quantitatively analyze the stance distribution of the information contained in the responses. The results showed that short responses tended to contain a lower proportion of neutral nuggets and a higher proportion of nuggets aligned with the query stance than long responses. This tendency was particularly clear for con queries and was observed in both LLMs. We also found that the strength of this tendency varied depending on the topic.

These findings suggest that response length is a factor that can influence the balance of viewpoints presented to users. Therefore, response length should be considered as an important design factor in conversational search systems, especially for controversial topics where stance distribution may influence user opinion formation.
In future work, we plan to conduct user experiments to examine whether differences in stance distribution caused by response length actually affect user opinions and decision-making.

\section*{Acknowledgments}
This work was supported by JSPS KAKENHI Grant Numbers JP24K03228 and JP25K03229.

\subsubsection*{Disclosure of Interests}
The authors have no competing interests to declare that are relevant to the content of this article.

\section*{Generative AI Usage Disclosure}
OpenAI GPT-4o and Google Gemini 2.5 Flash were used for response generation, and OpenAI GPT-4o was used for query generation, nugget segmentation, and stance labeling, as part of the experimental procedure described in Section~\ref{sec:experimental_design}.
We also used OpenAI ChatGPT and Google Gemini for editing and polishing author-written text. The authors reviewed all outputs and take full responsibility for the content of this paper.

\bibliographystyle{splncs04}
\bibliography{reference}

\end{document}